\RequirePackage{tikz}
\documentclass[pdflatex,sn-mathphys-num]{sn-jnl}

\usepackage{amsmath}
\usepackage{amssymb,amsfonts,amsthm}%
\usepackage{graphicx} % Required 
\usepackage{subcaption}
\usepackage{hyperref}
\usepackage{url}

\usepackage{natbib}

\usepackage[ruled,vlined,linesnumbered,algo2e]{algorithm2e}

\SetKwFunction{FFirstFitGroup}{FirstFitGroup}
\SetKwFunction{FMILPRegroup}{MILPRegroup}
\SetKwProg{Fn}{Function}{:}{}

\usepackage[capitalize]{cleveref}
\usepackage{enumerate}

\newtheorem{thm}{Theorem}

\newtheorem{coro}{Corollary}
\crefname{thm}{Theorem}{Theorems}
\crefname{prop}{Property}{Properties}
\crefname{cor}{Corollary}{Corollaries}
\newcommand{\taskSet}[0]{\mathcal{J}}
\newcommand{\taskPeriodSet}[1]{\mathcal{J}(#1)}
\newcommand{\task}[1]{J_{#1}}
\newcommand{\taskPeriod}[1]{T_{#1}}
\newcommand{\periodTask}[1]{\alpha_{#1}}
\newcommand{\periodSet}[0]{\mathcal{T}}
\newcommand{\period}[1]{T({#1})}
\newcommand{\proc}[1]{p_{#1}}
\newcommand{\proctimeSet}{\mathcal{E}}
\newcommand{\bigH}{\bar{H}}
\newcommand{\proctime}[1]{p(#1)}
\newcommand{\cmax}[0]{C^{\mathrm{mod}}_{\max}}

\definecolor{claudebeige}{RGB}{222,184,135}

\title[Scheduling periodic tasks]{Scheduling periodic tasks with harmonic periods and processing times on parallel resources}

\author*[1,2]{\fnm{Claire} \sur{Hanen}}\email{claire.hanen@lip6.fr}
\author[3,4]{\fnm{Josef} \sur{Grus}}\email{josef.grus@cvut.cz}
\author[4]{\fnm{Zdeněk} \sur{Hanzálek}}\email{zdenek.hanzalek@cvut.cz}
\author[5]{\fnm{Jan Karel} \sur{Lenstra}}\email{jan.karel.lenstra@cwi.nl}

\affil[1]{\orgname{Sorbonne University, CNRS, LIP6}, \orgaddress{\city{Paris}, \country{France}}}
\affil[2]{\orgname{University Paris Nanterre}, \orgaddress{\city{Nanterre}, \country{France}}}
\affil[3]{\orgdiv{DCE, FEE}, \orgname{Czech Technical University in Prague}, \orgaddress{\city{Praha}, \country{Czech Republic}}}
\affil[4]{\orgdiv{IID, CIIRC}, \orgname{Czech Technical University in Prague}, \orgaddress{\city{Praha}, \country{Czech Republic}}}
\affil[5]{\orgname{Centrum Wiskunde \& Informatica}, \orgaddress{\city{Amsterdam}, \country{Netherlands}}}

\abstract{Safety-critical systems such as automotive networks rely on time-triggered communication, where messages follow strictly periodic schedules computed offline for shared resources. A good schedule should also leave room for sporadic event-triggered messages handled at runtime. To capture this, we introduce the periodic makespan: the latest completion time of any task, taken modulo the shortest period. Minimizing it gives an idle interval of guaranteed length that recurs strictly periodically, instead of scattered gaps. We study non-preemptive periodic scheduling with harmonic periods, where each period divides the next. Even in this setting, deciding whether a schedule exists is strongly NP-complete. We build on an equivalence between this problem and a height-divisible two-dimensional packing problem. First, we show that scheduling on m identical parallel resources with strict assignment, where all occurrences of a task run on the same resource, reduces polynomially to the single-resource case. We then let the processing times form a second harmonic set, not necessarily related to the periods. We reinterpret the algorithm of Korst, Aarts and Lenstra (1996) as a packing procedure and prove that it minimizes the periodic makespan in polynomial time. This holds whether periods and processing times share one harmonic set or form two separate ones. Combined with the reduction, this gives a polynomial-time algorithm for parallel resources with strict assignment. In practice, the result supports choosing harmonic processing times as a design decision.}


\begin{document}
\maketitle

\section{Introduction}
% We first motivate our work, and then outline our contributions.
%\subsection{Motivation}
Time-triggered communication is a key technology for safety-critical cyber-physical systems, where periodic messages must be transmitted according to deterministic schedules.  

%Proper behavior of a control loop in a cyber-physical system is given by the Nyquist–Shannon sampling theorem, which requires uniformly spaced, periodic samples at a sampling rate strictly greater than twice the highest frequency component of the signal.
For example, Adaptive Cruise Control is a system for road vehicles that automatically adjusts speed to maintain a safe distance from vehicles ahead. The basic periodic tasks to be processed on Electronic Control Units of a car are sensor processing (e.g., vehicle speed, distance from the
vehicle ahead), control algorithm, and actuation (e.g., adjust the throttle position or activate the brake). The communication infrastructure of a car (e.g., FlexRay bus) supports many such control loops running in parallel while transmitting periodic messages. 
Safety-critical functions are often supported by time-triggered (TT) communications (e.g., static segment of FlexRay). Deterministic behavior is enabled by an offline-generated periodic schedule that specifies start times for periodic messages. It is an advantage if such a periodic schedule also accounts for event-triggered (EV) messages while avoiding a fragmentation of the space unused by TT messages, which relates to the concept of porosity optimization proposed by \citet{Steiner2011}.

Usually, signals are scheduled on communication links so that some time is left at the end of each interval with length equal to the least period to allow EV messages to be handled at runtime. To this purpose, we introduce the periodic makespan objective function to build efficient TT periodic schedules.

This paper extends the algorithm of \cite{korst1996scheduling} for scheduling tasks with divisible processing times and periods that minimizes the number of processors needed. We establish that if processing times and periods belong to two different harmonic sets, a schedule with minimum periodic makespan can be computed in polynomial time.

The extension is based on a 2D packing interpretation of the single resource problem shown in \cite{hanen2020periodic}. This packing structure also leads to considering multiple parallel identical resources with rigid assignment (all occurrences of a task are scheduled on the same processor) within the same framework.

%\subsection{Contributions}
%The main contribution of this paper is to identify a special case of single-resource PSP for which the scheduling sub-problem is polynomial, by extension of the Korst algorithm. Unlike in the work of Korst \cite{korst1996scheduling}, the special case considers separate harmonic sets of periods and processing times and minimizes the makespan of the periodic schedule.

%\subsection{Paper outline}
After reviewing related work in \cref{sec:related}, we present the periodic scheduling problem with harmonic periods in \cref{sec:PSP}, introduce the periodic makespan objective,  and recall how this problem relates to a special case of the 2D packing problem. We then establish a reduction of the parallel machine case to the case of a single resource. In \cref{sec:harmonicproctime} we introduce the special cases we study with harmonic processing times, and we show that a 2D packing version of Korst's algorithm solves the periodic makespan minimization problem when periods and processing times belong to two different harmonic sets, for a single resource and for parallel identical processors with rigid assignment. Eventually, conclusions are drawn in \cref{sec:conclusion}.

\section{Related work}\label{sec:related}

Periodic scheduling problems (PSPs) have been found in a wide range of cyber-physical applications, including automotive \citep{becker2016}, \citep{craciunas2014smt}, avionics \citep{AlSheikh2012avionicPeriodic}, \citep{beji2014smt}, and audio processing \citep{smith2020}. In particular, the FlexRay static-segment scheduling of \citet{lukasiewycz2009flexray, roy2016optimazingperiodsforcontrol} and the avionics scheduling formulations of \citet{Eisenbrand2010,eisenbrand2010solving} present some similarities in the problem definition. Related periodic and partitioned scheduling problems arise throughout the avionics and automotive domains: strictly periodic scheduling for integrated modular avionics (IMA) architectures \citep{AlSheikh2012avionicPeriodic}, greedy heuristics for distributing hard real-time applications on IMA platforms \citep{deroche2017avionicGreedyWithEnumearation}, matheuristics for large-scale avionics scheduling \citep{Karlsson2021MatheuristicConstraintAvionic}, and AUTOSAR-based scheduling and partitioning on multicore automotive ECUs \citep{monot2012autosarLptAndPartitioning,becker2016autosarIlp}. In \citet{zhao_optimal_2016}, rectangle packing was used to solve schedules with slot multiplexing. Beyond FlexRay, large-scale periodic scheduling has also been addressed for time-sensitive networking (TSN) \citep{vlk2022largescale,hellmanns2020industrial}.\citet{minaeva2021control} optimize control performance under automotive scheduling constraints.

A structurally similar challenge arises outside cyber-physical systems: in the periodic maintenance problem, a set of machines must each be serviced at recurring intervals using a single shared resource, and the resulting cyclic scheduling problem has been studied extensively in the operations research literature \citep{grigoriev2006} \citep{todosijevic2016}.

The periodic scheduling problem (PSP) we build on was shown to be strongly NP-complete already for two harmonic periods by \citet{korst1996scheduling}, who provided a polynomial algorithm that minimizes the number of parallel processors needed for the case when both periods and processing times belong to the same harmonic set of values.   \citet{cai1996nonpreemptive} studied non-preemptive scheduling of periodic tasks on uni- and multiprocessor systems under related periodicity assumptions. \citet{hanen2020periodic} established an equivalence between single resource periodic scheduling and a particular two-dimensional packing problem, which is the representation of a solution that we use throughout this paper and is detailed in \cref{sec:PSP}. In our previous work \citep{grus-periodic}, we extended the periodic scheduling model to chains of dependent tasks on dedicated resources; the present paper introduces the periodic makespan objective and extends PSP to a given number of parallel processors. \citet{rtasperiodminimization} recently addressed joint resource allocation and periodic scheduling, sharing our paper's combination of an assignment decision with a scheduling decision, but does not address the special case we consider here. A broad overview of periodic scheduling formulations and hardness results for time-triggered hard real-time systems is given in the survey by \citet{minaeva2022survey}.

The relation between packing and periodic scheduling of harmonic periods makes it necessary to consider the packing literature as well. It has been shown in \citet{Coffman_divisible}  that divisibility of values is an important way to reduce complexity or to get good approximations in bin packing, 2D packing, or 2D strip packing. However, the specificity of 2D packing associated with periodic scheduling induces properties that do not hold for general 2D packing, and on which we rely to get our polynomial algorithm.

\section{Periodic scheduling problem and packing}\label{sec:PSP}

In this section  we first define the single resource periodic scheduling problem with harmonic periods on a single resource, and we introduce the objective of periodic makespan $\cmax$.  We recall the relation between periodic scheduling with harmonic periods and Height Divisible 2D (HD2D) packing detailed in \citet{grus2024icores,grus-periodic}. We then show that minimizing the periodic makespan on parallel processors can be expressed as an equivalent single resource problem.
\subsection{Problem definition and objective}\label{sec:properties}
%\josef{Move the sections as discussed - Complexity and Polynomial Special Cases}

 The periodic scheduling problem (PSP) on a single resource consists of a set of non-preemptive tasks $\taskSet = \left\{\task{1},\dots,\task{i},\dots,\task{n}\right\}$. Each task models, e.g., one of the time-triggered signals. $\task{i}$ is associated with integer period $\taskPeriod{i}$ and integer processing time $\proc{i}$. A schedule defines a starting time $s_i$ for each task $\task{i}$ which executes for each integer $k\ge 0$ at time $s_i+k\taskPeriod{i}$, which is also known as a ``strictly periodic schedule'' or ``zero jitter schedule''. The schedule repeats itself completely each hyperperiod, which is the least common multiple of all periods. Tasks are to be scheduled on a single resource that performs at most one task at a time, so that any two occurrences $k,k'$ of two tasks $i,j\in\taskSet$ do not overlap: either $s_i+k\taskPeriod{i}+\proc{i}\le s_j+k'\taskPeriod{j}$ or $s_j+k'\taskPeriod{j}+\proc{j}\le s_i+k\taskPeriod{i}$.
 
\begin{figure}
\begin{subfigure}[c]{1.0\linewidth}
\centering
\[\begin{array}{|c|c|c|c|c|c|}
    \hline
    task&\task{1}&\task{2}& \task{3}&\task{4}&\task{5}\\
    \hline
    \proc{i}&1&3&3&3&1\\
    \hline
    \taskPeriod{i}&5&10&30&30&30\\
    \hline
%    h_i&6&3&1&1&1\\
%    \hline
\end{array}\]
\caption{An example of input data - an instance of PSP with harmonic periods}
\end{subfigure}

\vspace{0.8em}

\begin{subfigure}[c]{1.0\linewidth}
            \centering 
            \includegraphics[width=0.95\textwidth]{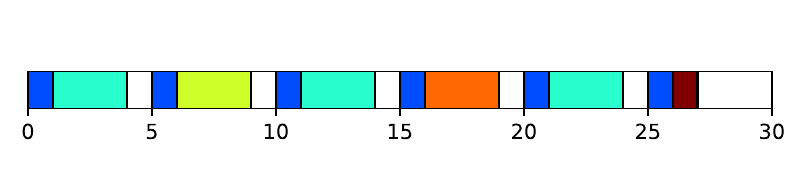}
            \caption{Schedule over a single hyperperiod of length 30.} 
\end{subfigure}

\vspace{0.8em}

\begin{subfigure}[b]{0.5\linewidth}
            \centering 
            \includegraphics[width=0.95\textwidth]{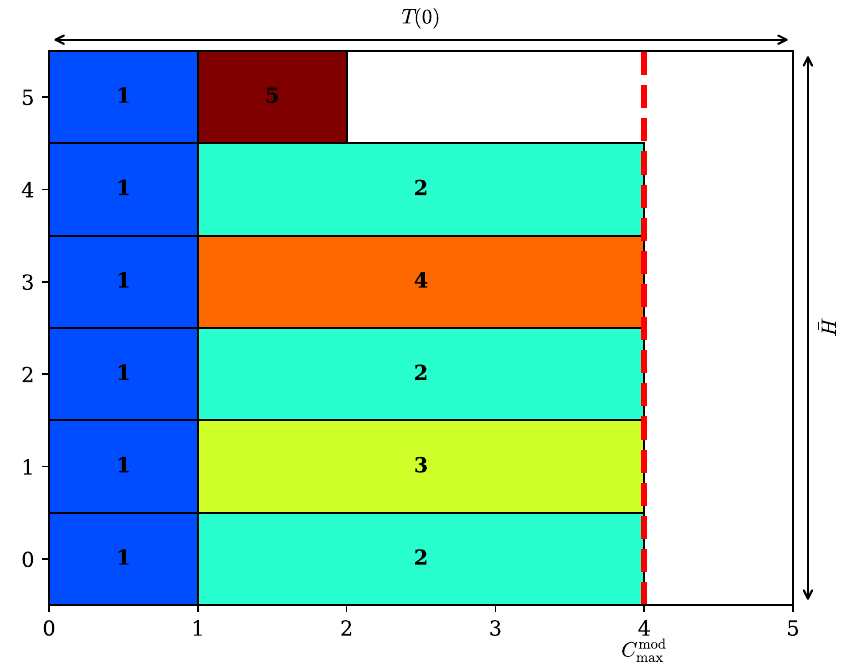}
\caption{Schedule of a single hyperperiod arranged in rows of length $\period{0}=5$.}
\end{subfigure}
\begin{subfigure}[b]{0.5\linewidth}
\centering
\includegraphics[width=0.95\textwidth]{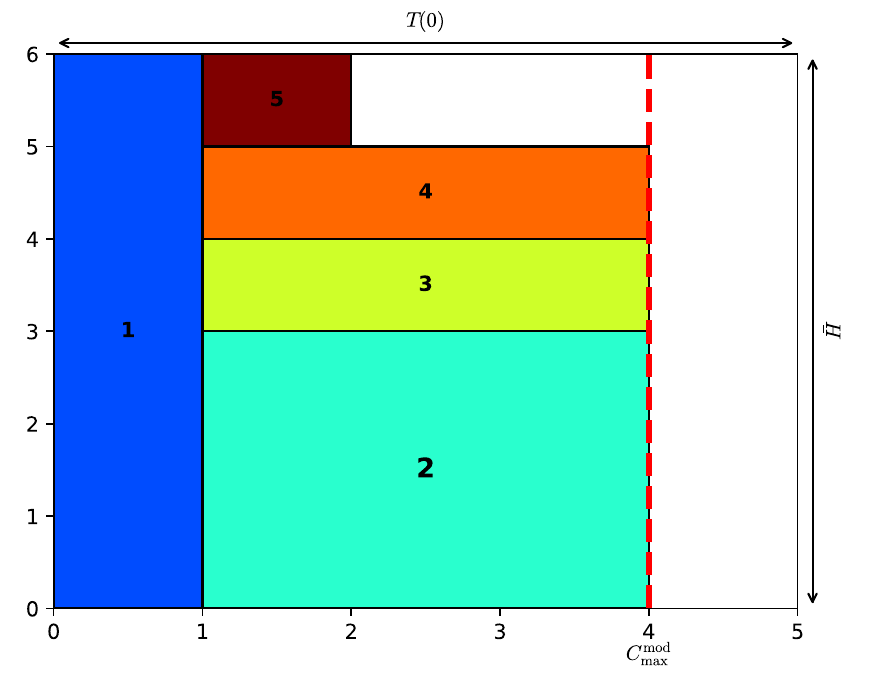} 
% \begin{tikzpicture}[every node/.style={scale=0.8},scale=0.8]

% \node[rectangle,draw,minimum width=5cm,minimum height=6cm] (1) at (0,0) {};
% \node[rectangle,draw,minimum width=3cm,minimum height=3cm,fill=blue] (2) at (-1,-1.5) {$R_2$};
% \node[rectangle,draw,minimum width=3cm,minimum height=1cm,fill=green] (3) at (-1,0.5) {$R_3$};
% \node[rectangle,draw,minimum width=3cm,minimum height=1cm,fill=orange] (4) at (-1,1.5) {$R_4$};
% \node[rectangle,draw,minimum width=1cm,minimum height=1cm,fill=pink] (5) at (-2,2.5) {$R_5$};
% \node[rectangle,draw,minimum width=1cm,minimum height=6cm,fill=blue!30] (6) at (1,0) {$R_1$};
% \draw[<->](-2.5,3.3)--node[above]{$\period{0}$}(2.5,3.3);
% \draw[<->](-2.8,3)--node[left]{$\bigH$}(-2.8,-3);
% \draw[-](1.5,-3)--(1.5,-3.2);
% \node[](7)at(1.5,-3.2){$\cmax=4$};
% %\node[circle,draw,minimum width=0.5cm] (2) at (-1,1) {$1$};
% %\node[circle,draw,minimum width=0.5cm] (3) at (0,1) {$2$};
% \end{tikzpicture}
\caption{Corresponding HD2D with \\ $h_1=6, h_2=3,h_3=h_4=h_5=1$} 
\end{subfigure}
\caption{An example with periodic makespan $\cmax=4$}
\label{fig:examplePSP}
\end{figure}

\paragraph{Example}
Consider five tasks depicted in \cref{fig:examplePSP}.a. A periodic schedule of these tasks is shown in \cref{fig:examplePSP}.b. %The corresponding rectangles $R_{1}\ldots R_{5}$ in Figure~\ref{fig:examplePSP}.b are to be packed into a bounding rectangle of height $\bigH=6$ and width $5$, the least period.

The existence of a single-resource feasible schedule has been shown to be NP-complete in \citet{cai1996nonpreemptive}. Some special cases have nice properties and applications in the field of time-triggered signals, when the set of periods and/or processing times has divisible sizes.

If periods belong to a set $\periodSet=\left\{\period{0},\dots,\period{u},\ldots,\period{r-1}\right\}$ of cardinality $r$, such that $\forall u\in\{1,\ldots,r-1\}, \period{u}=b_u\cdot\period{u-1}, b_u \in \mathbb{N},  b_u > 1$, the periods are said to be {\bf harmonic} and we call the problem PSP with harmonic periods abbreviated as PSP-HP. Note that the hyperperiod of PSP-HP is equal to the maximum period. Define the relationship $\periodTask{i}$ between period set and period of $\taskPeriod{i}$ via:

\begin{equation}
\taskPeriod{i} = \period{u} \iff \periodTask{i} = u 
\end{equation}

Then, for task $\task{i}$, $\periodTask{i}$ maps $\task{i}$ to one of the $r$ periods $\period{\periodTask{i}}$, partitioning $\taskSet$ to task-period sets $\taskPeriodSet{u}=\left\{\task{i}: \taskPeriod{i}=\period{u}\right\}$. 

In this PSP-HP problem, the existence of a schedule is still NP-hard \citep{korst1996scheduling}.

Let $s$ be a periodic schedule. We can assume without loss of generality that the schedule we consider satisfies $s_i\mod\period{0}+p_i\le  \period{O}$ for any task $i$. Indeed, we know from \cite{grus2024icores} that we can always schedule a job of $\period{0}$ at time $0$ (or shift the schedule so that it holds).
We define the periodic makespan of $s$, denoted by $\cmax(s)$, to be the maximum value of the completion time of a job modulo the least period $\period{0}$:
\begin{equation}
    \label{eq:cmax}
   C_i(s)=s_i\mod\period{0}+p_i,\quad \cmax(s)=\max_{i\in\{1,\ldots,n\}}C_i(s)
\end{equation}
%\[C_i(s)=\left\{\begin{array}{ll} \period{0} &if\ s_i\mod\period{0}+p_i\ge\period{0}\\
%(s_i+p_i)\mod\period{0} &otherwise\end{array}\right.\]
%\[\cmax(s)=\max_{i\in\{1,\ldots,n\}}C_i(s)\]

%In \citet{grus2024icores}, we proved that schedules in canonical form are dominant. In canonical schedules, in each interval of length $\period{0}$, tasks are scheduled in rate-monotonic order, i.e., ascendingly according to their periods. 

In the rest of this paper, we consider only the problem denoted by PSP-HP with harmonic sets of periods, aiming at minimizing $\cmax(s)$.

From an application point of view, if there is some bandwidth left (there are gaps in the schedule that could be occupied by additional tasks), we prefer to obtain a solution (a schedule of periodic time-triggered messages) with non-fragmented idle times that can be further used by sporadic event-triggered messages. While minimizing the $\cmax$ value, we get an idle-time interval of at least $\delta=\period{0}-\cmax$ strictly periodically every $\period{0}$. This also provide us with a flexibility to schedule additional short-period task in the already fixed schedule if necessary.

 An application may prefer a longer idle-time interval ( $2 \cdot \delta$, for example), less often (every $\period{1}$, for example). This soft requirement extends our problem statement, but it is easy to model: we create an additional dummy task with a processing time of $2 \cdot \delta$ and a period of $T(1)$. When the single resource schedule is feasible, the soft requirement is fulfilled; otherwise, it has to be rejected.

\subsection{PSP-HP and HD2D packing}
A bijective mapping between PSP-HP and a particular 2D-packing problem called HD2D has been established in  \citet{hanen2020periodic}, and the two problems are shown to be equivalent. The mapping is defined as follows:

Each task $\task{i}$ is associated with a rectangle $R_{i}$ of width $\proc{i}$ and height $h_i=\frac{\period{r-1}}{\taskPeriod{i}}$.
These rectangles have to be packed into a bounding rectangle of width $w=\period{0}$ and of height $\bigH=\frac{\period{r-1}}{\period{0}}$.
In a feasible height-divisible packing (HD2D), any two rectangles do not overlap, and for each $i\in \{1\ldots n\}$, the vertical coordinate of rectangle $R_i$ must be an integer multiple of $h_i$.
Notice that $h_i\in\{H(0),H(1),\ldots,H(r-1)\}$ with $H(0)=\bigH,~H(r-1)=1$, and $H(u)=\frac{\period{r-1}}{\period{u}}=\Pi_{v=u+1}^{r-1}b_v$ for $0\le u<r-1$. This means that the larger the period of the task, the smaller the height of the corresponding rectangle. Also, for any period $\period{u}$, $u\in\{1,\ldots,r-1\},~b_uH(u)=H(u-1)$.

The periodic-makespan $\cmax(s)$ of a schedule is then the rightmost horizontal coordinate of a rectangle in the associated packing. From a 2D-packing point of view, this objective is similar to a usual strip packing objective (minimizing the width of the strip for a given height).

For the example depicted in \cref{fig:examplePSP}, the corresponding rectangles $R_{1}\ldots R_{5}$ are to be packed into a bounding rectangle of height $\bigH=6$ and width $5$, the least period. In \cref{fig:examplePSP}.c, a periodic schedule is shown by a Gantt chart with stacking intervals of least period on top of each other, and the corresponding HD2D packing is shown in \cref{fig:examplePSP}.d. Both the schedule and the packing are in so-called canonical form (details in \citet{grus2024icores}). In the case of packing, this means that for each rectangle with $h_i$ it holds that all the rectangles to its left have the height greater or equal than $h_i$. Note that each task and its individual occurrences have the same color as the corresponding rectangle. 

\begin{figure}[h]
    \centering
    \begin{subfigure}{\textwidth}
        \centering
        {\footnotesize\begin{tabular}{|c|c|c|c|c|c|c|}
        \hline
        rectangle & $R_1$ & $R_2$ & $R_3$ & $R_4$ & $R_5$ & $R_6$\\ \hline
        height    & 1 & 1 & 1 & 1 & 2 & 2\\ \hline
        width     & 3 & 2 & 2 & 1 & 1 & 1\\ \hline
        \end{tabular}}
        \caption{An instance}
        \label{fig:instance}
    \end{subfigure}

    \vspace{0.5em}

    \begin{subfigure}{0.45\textwidth}
        \centering
        \includegraphics[width=0.95\textwidth]{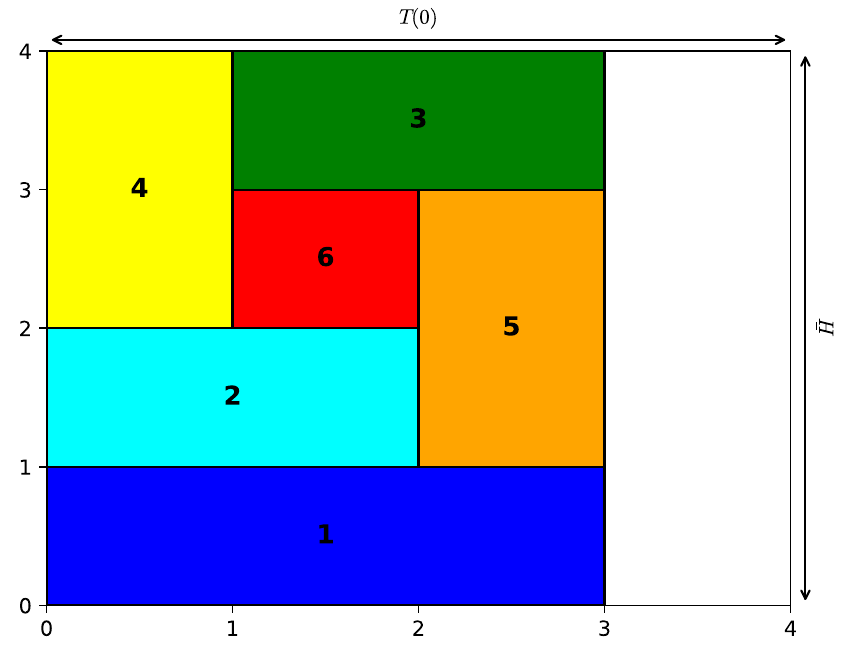}
        \caption{An optimal strip packing of width $3$ with $\bigH=4$}
        \label{fig:strip}
    \end{subfigure}
    \hfill
    \begin{subfigure}{0.45\textwidth}
        \centering
        \includegraphics[width=0.95\textwidth]{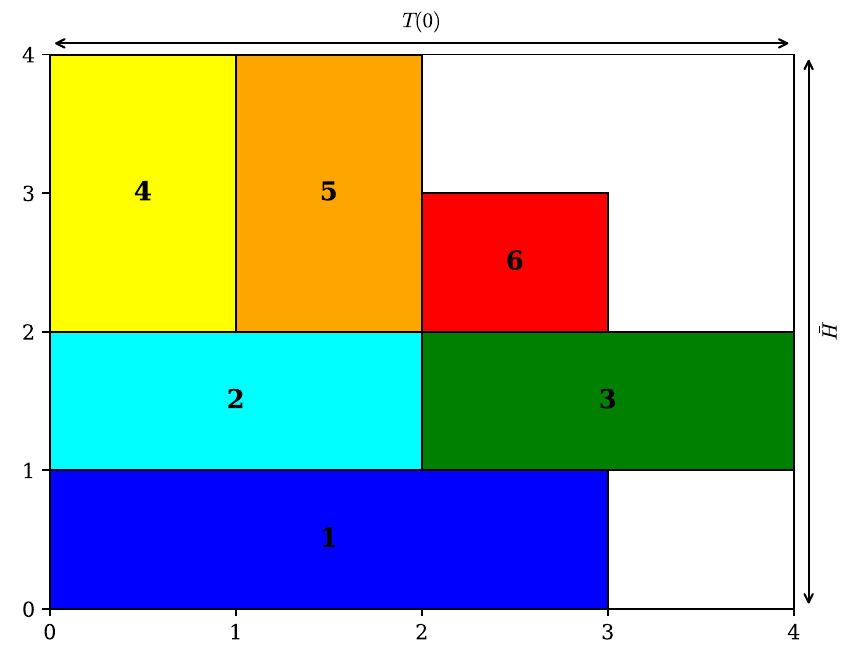}
        \caption{An HD2D packing with optimal periodic makespan $4$}
        \label{fig:makespan}
    \end{subfigure}
    \caption{Comparison between strip packing and HD2D packing}
    \label{fig:compare}
\end{figure}

This visualization, especially the packing one, will be utilized in the next sections for its clarity. Observe that the HD2D packing does not represent all packings, and in particular that the periodic makespan of an HD2D instance does not coincide with the best 2D strip packing of the rectangles, as shown by the following example. \cref{fig:compare} compares two packings of the rectangles. In  \cref{fig:strip} the rectangles are packed in a compact way, so that the width of the strip is optimal. However the packing is not HD2D since rectangle $R_6$ has a vertical coordinate which is not a multiple of its height, $2$. Due to rectangle $R_1$ the two rectangles of height $2$ should be packed either to complete at time $4$ or in the other half of the bounding rectangle, which leads in any case to a periodic makespan of $4$. This proves that all the results on usual 2D strip packing do not completely apply here and motivates the study of this special case.

\subsection{PSP-HP on parallel processors with strict assignment}
Assume now that we can schedule the periodic tasks on $m$ parallel identical processors, with a strict assignment:  assuming once a task is assigned a processor, all its occurrences are performed by this processor.  This is a quite usual assumption for applications. 

The packing interpretation of the schedule on each processor leads to packing the rectangles associated with tasks in $m$ rectangles of width $w=\period{0}$ and height $\bigH'=m\bigH=m\frac{\period{r-1}}{\period{0}}$. 

Now, if we pack all bounding rectangles one upon another, to get a new big rectangle of height $m\bigH$ and width $w$, obviously, this new bounding rectangle has a height which is a multiple of the tasks rectangle's heights.  The resulting packing has the property that for each task $i$, the horizontal coordinate does not change, and the vertical coordinate is still a multiple of $h_i$. Indeed, if $i$ is mapped onto processor $k$, with vertical coordinate $y_i$ in the original packing, its vertical coordinate is now $(k-1)\bigH+y_i$. As $h_i$ divides $\bigH$, we get the result.

So, the resulting packing is a single resource packing of the instance $\mathcal{I}'$ built as follows:
Same set of tasks, each task $i$ has the same processing time but has a period $\periodTask{i}'=m\periodTask{i}$.  To these tasks we add a dummy task $d$ of period $\period{0}$ with null processing time, so that $\period{0}$ is still the least period of the instance. The periodic makespan of this single resource schedule is the same as the periodic makespan in the original instance.

Conversely, if we are given an HD2D packing of the rectangles of instance $\mathcal{I'}$, then the associated rectangles are the same as in the original instance and the vertical coordinate $y_i'
$ of rectangle $R_i$ is a multiple of $h_i$ and can be decomposed as $y_i'=k\bigH+y_i$, so that task $i$ is scheduled on machine $k+1$, with vertical coordinate of its rectangle $y_i$.

This leads to the following result:
\begin{thm}
    \label{thm:parallel}
    Problem PSP-HP on parallel processors with strict assignment  polynomially reduces to PSP-HP on a single resource.
\end{thm}

\begin{figure}
    \centering
    \includegraphics[width=0.8\linewidth]{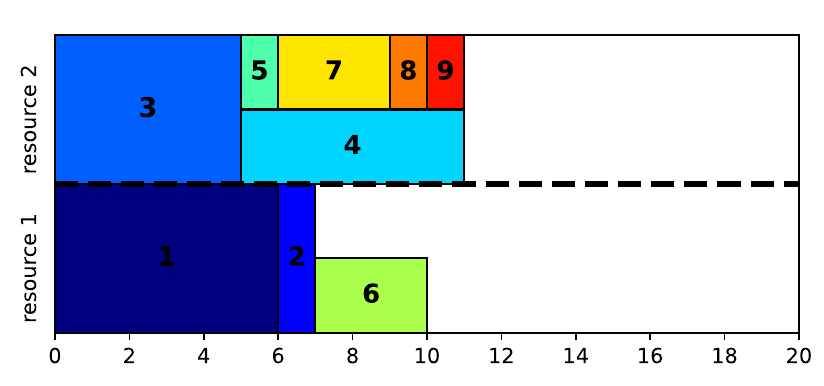}
    \caption{Solution minimizing $\cmax$ for two parallel resources. Original periods $\period{0}=20, \period{1}=40$ were transformed, given $m=2$, to periods 20, 40, and 80.}
    \label{fig:tworesource}
\end{figure}

An example of using the proposed method for parallel processors is shown in \cref{fig:tworesource}. With $m=2$, the original set of periods with values $20,40$ was expanded with one additional period, and a null-processing-time task with period $20$ was added. The solution can be split between the two resource via the dashed line. 

\section{Harmonic processing times}
\label{sec:harmonicproctime}
 In this section, we extend Korst's results to the periodic scheduling problem minimizing $\cmax$ where the tasks' processing times belong to a separate harmonic set, compared to the harmonic periods set.
 \subsection{Two special cases}
 We consider two special cases of the problem PSP-HP on a single resource.

 We call the Periodic Scheduling Problem with Separate Harmonic values, denoted by PSP-SH, the problem in which periods belong to a harmonic set $\{\period{0},\ldots,\period{r-1}\}$ as in PSP-HP, and processing times of tasks belong to another harmonic set $\proctimeSet=\left\{\proctime{0},\dots,\proctime{u},\ldots,\proctime{m-1}\right\}$ with $\proctime{u}=c_u\cdot\proctime{u-1}$,  and $\proctime{m-1}\le \period{0}$.

If, moreover, the maximum processing time $\proctime{m-1}$ divides the minimum period $\period{0}$, so that periods and processing times belong to the same harmonic set of values, the problem is called a Periodic Scheduling Problem with Combined Harmonic values and is denoted PSP-CH.

\subsection{Packing Interpretation of Korst Algorithm for PSP-CH on a single resource}
In \cite{korst1996scheduling}, the authors provide a polynomial algorithm that computes the minimum number of processors necessary to execute an instance of the PSP-CH problem. It can naturally be used to check whether a single-resource schedule exists. Let us first interpret the Korst algorithm as a packing algorithm (please refer to \cite{korst1996scheduling} for the original description of the algorithm).

The general idea is to consider that the algorithm maintains a list $\mathcal{L}$ of empty rectangles of any height in the set $\{H(0), H(1),\ldots, H(m-1)\}$. Initially $\mathcal{L}$ cuts the bounding rectangle into $\frac{\period{0}}{\proctime{m-1}}$ empty rectangles of height $\bigH$ and width $\proctime{m-1}$. The algorithm performs three nested loops (outer, middle, and inner loops). The outer loop processes rectangles in decreasing order of their width. Let $\proctime{w}$ be the current width. The middle loop processes rectangles of width $\proctime{w}$ by decreasing height. The inner loop packs the current rectangle $R_{i}$ or detects infeasibility as follows.
 While there is an empty rectangle in $\mathcal{L}$ with a height $H(u)$ not less than $h_i$ and the same width $\proctime{w}$ (if no such rectangle exists, the instance is infeasible and the algorithm stops) the innermost loop picks such a rectangle with least height $H(u)$, and either packs $R_i$ in this rectangle if $H(u)=h_i$  and ends the innermost loop iteration, or if $H(u)>h_i$ it cuts the empty rectangle by horizontal cuts into $b_{u+1}$ empty rectangles of height $H(u+1)$. This process is iterated while $R_i$ is not packed or infeasibility is detected.
When all rectangles with width $\proctime{w}$ have been mapped, at the end of the outer loop, the algorithm cuts vertically each remaining empty rectangle of width $\proctime{w}$ in $\mathcal{L}$ into $c_w$ rectangles of width $\proctime{w-1}$, and proceeds with the next outer loop iteration. After the outer loop, all remaining empty rectangles of height $\bigH$ are moved to the right of the bounding rectangle. 

The key detail is that horizontal cuts are repeatedly performed until an empty rectangle has exactly the required height $h_i$, while vertical cuts happen only after all rectangles of the current width $\proctime{w}$ have been processed.

This algorithm will be referred to as the Korst packing algorithm.

Notice that the periodic makespan of the schedule is then $\period{0}$ minus the sum of the widths of the remaining empty rectangles of height $\bigH$.

Notice that due to the symmetry between length and height, another version of this algorithm could order lexicographically (decreasing)  $(h_i,\proc{i})$, and split vertically, then horizontally, but would not have the same properties with respect to the periodic makespan.% We refer to this as the symmetric Korst algorithm.

{\small\begin{algorithm}[H] 
\caption{Korst Packing algorithm} \label{alg:packing} \KwIn{A set of rectangles with harmonic heights and harmonic widths }\KwOut{A packing of all rectangles or \textsc{Infeasible}} 
Initialize the list $\mathcal{L}$ of empty rectangles by vertically cutting the bounding rectangle into $\frac{\period{0}}{\proctime{m-1}}$ empty rectangles, \;

\ForEach{width $\proctime{w}\in \proctimeSet$ in decreasing order}{ 

\ForEach{rectangle  $R_i$ of width $\proctime{w}$ in non increasing order of $h_i$}{ $packed \gets \textnormal{false}$\; 
\While{$packed = \textnormal{false}$}{ Find an empty rectangle $E \in \mathcal{L}$ with width $\proctime{w}$ and height $H(u) \geq h_i$, choosing one of minimum height $H(u)$\; 

\If{no such rectangle $E$ exists}{ \Return{\textsc{Infeasible}}\; } \If{$H(u) = h_i$}{ Pack $R_i$ into $E$ ; Remove $E$ from $\mathcal{L}$ ; $packed \gets \textnormal{true}$\; } 

\Else{ Remove $E$ from $\mathcal{L}$\; Horizontally cut $E$ into $b_{u+1}$ empty rectangles of height $H(u+1)$ and width $\proctime{w}$\; Add the resulting rectangles to $\mathcal{L}$\; } } } 

\ForEach{remaining empty rectangle $E \in \mathcal{L}$ with width $\proctime{w}$}{ Vertically cut $E$ into $c_w$ empty rectangles of width $\proctime{w-1}$\; 

Replace $E$ in $\mathcal{L}$ with the resulting rectangles\; } } 
Move the empty rectangles with height $\bigH$ to the right of the bounding rectangle and sum their width in $W$\; \Return{ the packing and $\cmax=\period{0}-W$}\; \end{algorithm}

}

\subsection{Properties of the Korst Packing Algorithm}\label{sec:korst-properties}
Observe that the rectangles with the smallest width are considered in the last iteration of the outer loop in the Korst packing algorithm. And if some of them have the maximum height $\bigH$ (corresponding to tasks with the least period), they will always be packed into empty rectangles issued from vertical cuts only. This remark will allow us to guarantee that if the instance is feasible, the Korst packing algorithm produces a packing with minimum periodic makespan $\cmax$.

\begin{thm}
The Korst packing algorithm computes a packing with minimum periodic makespan $\cmax$ for the PSP-CH problem.
\label{thm:korstcmax}
\end{thm}
\begin{proof}
We know from \cite{korst1996scheduling} that this algorithm checks feasibility for PSP-CH instances. Assume that the optimal makespan is $C$. Then, if we add to the instance $\period{0}-C$ tasks of period $\period{0}$ and processing time $1$, the instance is still feasible, and the corresponding rectangles of width $1$ and height $\bigH$ can be packed to the right of the big rectangles.

We notice that these dummy rectangles have width $1$ and height $\bigH$, so assume that we apply the Korst packing algorithm to the original instance plus the dummy rectangles, and get a feasible packing.
According to the algorithm, the dummy rectangles will be considered before rectangles with width $1$ and lower height (due to the middle loop), and after all rectangles with larger width in the algorithm. In the iterations of the middle loop where these rectangles are considered, all remaining empty rectangles have width $1$. The packing of a dummy rectangle cannot induce a horizontal cut in the innermost loop. So, the algorithm will pack the next rectangles exactly as if the dummy rectangles were not considered, either using empty rectangles with height less than $\bigH$, or horizontally cutting a rectangle of height $\bigH$. Moreover, at the end, the dummy rectangles can be moved to the right as if they were empty rectangles. This implies that the original Korst packing (without the dummy rectangles) computes a schedule that minimizes $\cmax$ (otherwise it would output infeasibility for our instance with dummy rectangles).
\end{proof}
We can now prove another property of the Korst packing algorithm: there is no need to have combined harmonic periods and processing times; separated harmonic values are sufficient:
\begin{thm}
 The Korst packing algorithm computes the minimum periodic makespan for the PSP-SH problem in polynomial time.
 \label{thm:korstdivisible}
\end{thm}
\begin{proof}
    Let us consider an instance $I$ of PSP-SH with separated harmonic sets for periods and processing times. We modify the instance to have an instance $I'$ of PSP-CH by considering a $\period{0}'=\lceil\frac{\period{0}}{\proctime{m-1}}\rceil\cdot\proctime{m-1}$ and then the next periods are such that $\period{u}'=b_u\period{u-1}'$.  Task $\task{i}$ with period $\period{\periodTask{i}}$ will then have period $\period{\periodTask{i}}'$ in instance $I'$. Observe that in $I'$ periods and processing times are still harmonic, and that $\proctime{m-1}$ divides $\period{0}'$, so $I'$ is a PSP-CH instance. Note that in the associated packing problem, the bounding rectangle has the same height in $I'$ and in $I$, and the rectangles associated with tasks have the same shape as in $I$. According to \cref{thm:korstcmax}, the Korst algorithm will provide on instance $I'$ a packing of minimum periodic makespan $\cmax$. So either $\cmax$ is greater than the original $\period{0}$, which means that the instance is infeasible, or it provides a packing that would fit in the bounding rectangle of instance $I$ and has minimum periodic makespan. 
\end{proof}

Let us consider the following example, in which we clearly have separate harmonic sets. The modified instance on which the Korst packing algorithm is used is depicted in the following table  (we have $\lceil\frac{\period{0}}{\proctime{3}}\rceil=\lceil\frac{14}{6}\rceil=3$).
\[\begin{array}{|c|c|c|c|c|c|c|c|c|}
\hline
task&J_1&J_2&J_3&J_4&J_5&J_6&J_7&J_8\\ \hline
\proc{i}&3&6&3&3&1&6&3&1\\ \hline
\taskPeriod{i}&14&28&28&28&28&56&56&56\\ \hline
\taskPeriod{i}'&18&36&36&36&36&72&72&72\\ \hline
\end{array}\]

\begin{figure}[htbp]
    \centering

       \begin{subfigure}[b]{0.49\textwidth}
            \centering
            \includegraphics[width=0.99\textwidth]{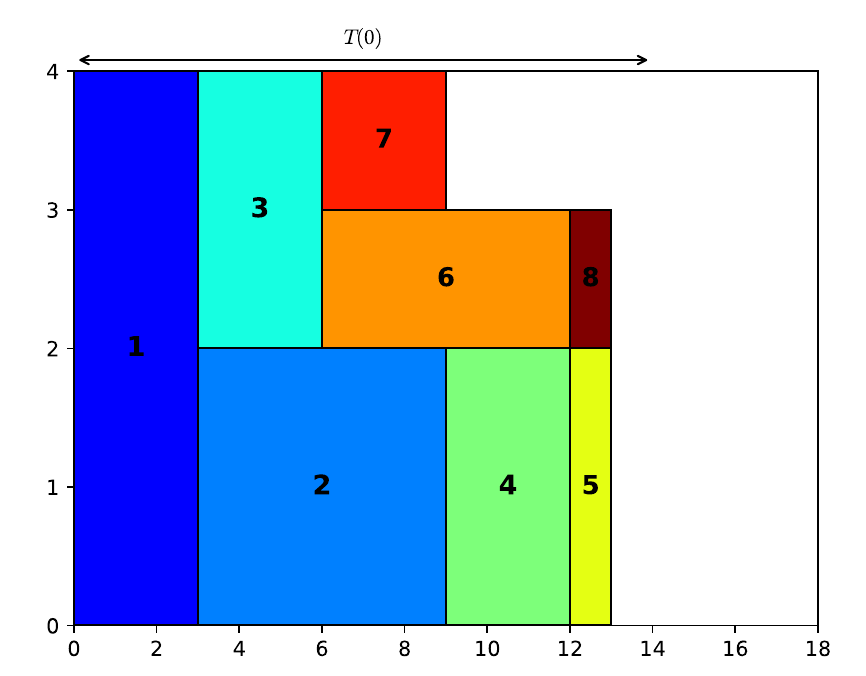}
            \caption{Optimal solution organized in canonical form}
            \label{fig:canonical}
        \end{subfigure}
        \hfill
        \begin{subfigure}[b]{0.49\textwidth}
            \centering
            \includegraphics[width=0.99\textwidth]{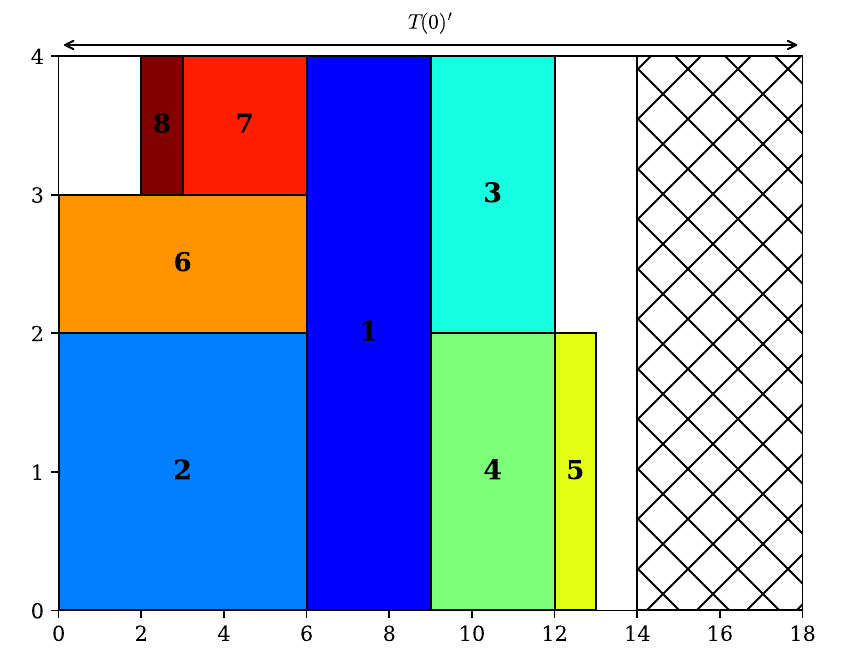}
            \caption{Optimal solution obtained by modified Korst}
            \label{fig:korst-fig}
        \end{subfigure}
        \caption{Comparison of the optimal schedules with $\cmax=13$. The left one is obtained using MILP, while the right one is obtained using the modified Korst algorithm, with $\period{0}'=18$ while $\period{0}=14$ to be divisible by the maximum processing time $6$. Original period $\period{0}$ and modified $\period{0}'$ are highlighted. Extra allocated space introduced for the Korst packing algorithm is shown using crosses in \cref{fig:korst-fig}.} 
        \label{fig:canonicalkorstcomp}
\end{figure}

The instance was solved using mixed-integer linear programming (MILP) inspired by \cite{grus2024icores}, recovering the solution in the canonical form in \cref{fig:canonical}. After the transformation, the minimum period is set to 18, making the Korst algorithm applicable (see annotations in \cref{fig:canonicalkorstcomp}). The result is shown in \cref{fig:korst-fig}. Clearly, the solution is of the same quality and could be transformed into canonical form. But we can see the order the rectangles were packed, starting with the widest ones $R_2$,$R_6$,   continuing with narrower ones $R_1$,$R_3$,$R_4$,$R_7$ (above $R_6$)  and finally $R_5$,$R_8$, using new  empty rectangle for $R_5$ and  above $R_6$ for $R_8$.

Now, as a direct outcome of \cref{thm:parallel} and \cref{thm:korstdivisible} we deduce the following result:
\begin{coro}
    The PSP-SH scheduling problem on parallel identical processors with rigid assignment can be solved in polynomial time.
\end{coro}

\section{Conclusion}\label{sec:conclusion}
In this paper, we investigated special cases of periodic scheduling problems with harmonic periods and processing times. We introduced the objective function called periodic makespan. Minimizing this function aims at leaving enough space for sporadic messages in the schedule.

By using a 2D packing representation of a schedule and reinterpreting Korst's algorithm, we proved that the problem of minimizing the periodic makespan of schedules of tasks with periods and processing times belonging to two distinct harmonic sets on parallel processors with rigid assignment can be solved in polynomial time.

From an engineering perspective, this legitimates the use of harmonic processing times when it is a design decision. From a theoretical point of view, the packing view of a periodic schedule with harmonic periods could also lead to approximation algorithms. Other objective functions could also be considered.

\section*{Acknowledgments}
This work was co-funded by the European Union under the project ROBOPROX (reg. no. CZ.02.01.01/00/22\_008/0004590) and by the Grant Agency of the Czech Republic under the Project GACR 25-17904S.

\section*{Declaration of Generative AI and AI-Assisted Technologies in the Manuscript Preparation Process}
During the preparation of this work, the authors used Claude (Anthropic) in order to improve the language, clarity and presentation of the manuscript. After using this tool, the authors reviewed and edited the content as needed and take full responsibility for the content of the published article.

% Springer Nature templates typically use natbib with a Springer .bst (e.g., sn-mathphys).
% If sn-mathphys.bst is present in your template files, keep the next line; otherwise switch to a .bst your journal requests.
\bibliographystyle{sn-mathphys-num}
\bibliography{bibliography}

\end{document}